\documentclass[11pt]{article}

\usepackage[T1]{fontenc}
\usepackage{lmodern}
\usepackage[margin=1in]{geometry}
\usepackage{float}
\usepackage{graphicx}
\usepackage{xcolor}
\usepackage{amsmath}
\usepackage{booktabs}
\usepackage{url}
\usepackage[hidelinks]{hyperref}
\usepackage{orcidlink}

\newcommand{\wF}{w_{\mathrm{F}}}
\newcommand{\wE}{w_{\mathrm{E}}}
\newcommand{\ulp}{\ensuremath{\mathit{ulp}}}

\title{Faithful Single-Precision Floating-Point Tangent for FPGAs}

\author{Martin Langhammer\,\orcidlink{0000-0001-8206-2077}\\
  \small Altera, London, UK\\
  \small\href{mailto:martin.langhammer@altera.com}{\texttt{martin.langhammer@altera.com}}
  \and
  Bogdan Pasca\,\orcidlink{0000-0002-5454-4375}\\
  \small Altera, Paris, France\\
  \small\href{mailto:bogdan.pasca@altera.com}{\texttt{bogdan.pasca@altera.com}}
}
\date{}

\begin{document}

\maketitle

\begin{abstract}
This paper presents an FPGA-specific implementation of the floating-point tangent function. The
implementation inputs values in the interval $[-\pi/2, \pi/2]$, targets the IEEE-754
single-precision format and has an accuracy of 1~\ulp. The method presented in this paper uses an unconventional approach to calculate the tangent function. We first recursively expand the identity to create a seemingly much more complicated set of expressions, but on closer examination, many of the bits created fall outside the precision of the single precision floating point representation. Many of the operations can be removed or require only a subset of their outputs, greatly simplifying the calculation, even compared to the original identity. As a result, the floating point tangent can be calculated entirely using integer operations with modest precision, although a more direct (fewer individual operations) versions can be achieved using floating point operators.

We compare both integer and floating point versions, targeting the Altera Agilex~7 devices. Interestingly, although the hard floating-point version uses fewer logic resources, the separately rounded denominator product does not preserve the original accuracy bound.
\end{abstract}


\section{Introduction}
Many hardware implementations of trigonometric functions use the CORDIC family of algorithms
\cite{shang12,garcia06}. Iterative implementations consume low resources and are preferred when
implemented in the floating-point unit of embedded processors. Unrolled implementations are often
encountered in computational datapaths targeting high throughputs. These are recognized to be very
stressful to support in FPGAs due to the multiple, deep arithmetic structures, with each level
containing a wide adder. Chip-filling designs using such structures are usually unable to close
timing at high fmax \cite{bdti11}.

Architectures based on polynomial approximations can be used to implement the sine, cosine and
division based on the inverse \cite{pasca12}. These approaches map better to the recent FPGAs
containing thousands of multiplier and embedded memory blocks but can be quite wasteful when
implementing the tangent operation by operator assembly \cite{flopoco11,langhammer09}.

In this work the integer based implementation of the floating-point tangent function is implemented as a \emph{fused operator}. We
present a step-by-step error analysis which allows optimizing the internal operations by computing
just-right for obtaining a faithfully rounded implementation. The results presented in
Section~\ref{sec:results} show the superiority of this approach compared to the best polynomial
approximation implementations.

We originally reported the integer implementation~\cite{fpga13} on Stratix~IV~\cite{altera2012stratix4} and the hard floating-point implementation~\cite{arith17} on Arria~10~\cite{altera_arria10_product}. Here we map both architectures to Agilex~7~\cite{altera_agilex7_overview}.

\begin{figure}[tbp]
  \centering
  \includegraphics[width=0.85\linewidth]{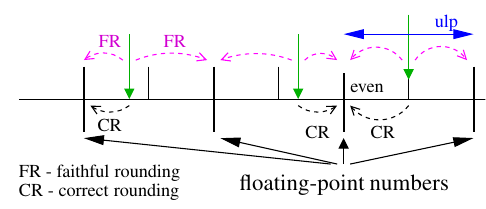}
  \caption{IEEE-754 round to nearest (CR) versus the relaxed faithful rounding (FR) used for elementary functions. Long ticks are floating-point numbers; at a midpoint tie, ties-to-even selects the value with an even significand.}
  \label{fig:rounding}
\end{figure}

\section{Background}
The IEEE-754 standard for floating-point arithmetic (revised in 2008) \cite{ieee754} represents
binary floating-point numbers using a three element tuple: sign (1 bit), exponent ($\wE$ bits) and
fraction ($\wF$ bits) -- $(s, e, f)$ such that: $x = (-1)^s 2^e 1.f$. The widths of the fields
defines the supported formats: $(1, 8, 23)$ for single precision and $(1, 11, 52)$ for double
precision.

Let $x$, $y$ and $q$ be floating-point numbers such that $q = \circ(x \mathbin{\mathrm{op}} y)$ where
$(\circ)$ denotes rounding an infinitely accurate result to the target format. Rounding to nearest is
desired as it provides the best accuracy (maximum error of 1/2~\ulp{} where the \ulp{} denotes the
unit in the last place). For elementary functions round to nearest is very difficult to obtain --
problem called the Table Maker's Dilemma \cite{muller10}. For these functions implementations
diverge from the standard and implement the relaxed \emph{faithful rounding}
(Figure~\ref{fig:rounding}) with a maximum error of 1~\ulp.

\section{Algorithm}
We present here the algorithm used to compute a faithfully accurate floating-point tangent in single
precision, where the input interval is restricted to $[-\pi/2, +\pi/2]$. This type of operator can
be directly used in datapaths where we can bound beforehand the range of the input variable. In
order to obtain an operator for the full floating-point input range a supplementary range-reduction
step is required \cite{detrey07a,payne83} which is currently outside the scope of this work.

Tangent is symmetrical to the origin: $\tan(-x) = -\tan(x)$; this allows restricting the
computation to positive arguments $[0, \pi/2)$.

The Taylor expansion for the tangent is
\begin{equation}
  \tan(x) = x + \frac{1}{3}x^3 + \frac{2}{15}x^5 + \ldots \qquad x \in \left(\frac{-\pi}{2}, \frac{\pi}{2}\right)
  \label{eq:taylor}
\end{equation}

If $x$ is very small ($< 2^{-\wF/2}$) a good approximation for $\tan(x)$ is $x$. This is because the higher order terms in Equation~\ref{eq:taylor} have weights lower than the LSB of $x$
and are shifted-out in the final summation. This is a well known property of the floating-point
sine and tangent functions. The dynamic range of the input is therefore limited to
$[2^{-\wF/2}, +\pi/2]$, allowing the input to the function to be represented in an error-free
fixed-point format with $1 + \wF + \lceil \wF/2 \rceil$ bits (24+12=36 bits for single precision).

The following mathematical identity holds true for tangent:
\begin{equation}
  \tan(a + b) = \frac{\tan(a) + \tan(b)}{1 - \tan(a)\tan(b)}
  \label{eq:sum2}
\end{equation}
this can be recursively expanded to:
\begin{equation}
  \tan(a + b + c) =
  \frac{\dfrac{\tan(a) + \tan(b)}{1 - \tan(a)\tan(b)} + \tan(c)}
       {1 - \dfrac{\tan(a) + \tan(b)}{1 - \tan(a)\tan(b)}\tan(c)}
  \label{eq:sum3}
\end{equation}

Building a faithfully accurate floating-point tangent requires the final error to be less than
1~\ulp. The final error has two components: $E_{\mathrm{total}} = E_{\mathrm{approx}} +
E_{\mathrm{round}}$. The rounding error ($E_{\mathrm{round}}$) is a bound on the maximal error done
when packing a possibly infinitely accurate result into the target format. Rounding to nearest will
yield a maximal error of 1/2~\ulp. The approximation error ($E_{\mathrm{approx}}$) includes both the
method errors and the errors due to implementation optimizations (datapath trimmings). The objective
is to keep the sum of these errors smaller than 1/2~\ulp.

The proposed architecture is based on Equation~\ref{eq:sum3}, which is implemented as a
floating-point multiplication between the numerator ($n$) and the inverse of the denominator
($id$): $p = n \times id$. In the following equation, tilde variables are approximations. The
approximation error is computed as $E_{\mathrm{approx}} = |(\tilde{p} - p)/p|$.
\begin{equation}
  \begin{aligned}
    p &= n \times id; \\
    \tilde{p} &= \tilde{n} \times \tilde{id} \\
      &= n(1 + \varepsilon) \times id(1 + \varepsilon) \\
      &= n \cdot id + 2 \cdot n \cdot id \cdot \varepsilon + n \cdot id \cdot \varepsilon^2. \\
    E_{\mathrm{approx}} &= |(p - \tilde{p})/p| \\
      &= |(2 \cdot n \cdot id \cdot \varepsilon + n \cdot id \cdot \varepsilon^2)/(n \cdot id)| \\
      &= |2\varepsilon + \varepsilon^2| \le 1/2 \cdot 2^{-p}
  \end{aligned}
  \label{eq:error}
\end{equation}

\begin{figure}
  \centering
  \includegraphics[width=0.85\linewidth]{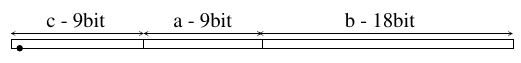}
  \caption{The fixed-point decomposition of the input argument $x$}
  \label{fig:decomposition}
\end{figure}

From Equality~\ref{eq:error}, where $p = 24$ for single-precision results that the value of
$\varepsilon$ should be slightly smaller than $2^{-26}$ which translates into slightly better than
$1/4\,\ulp$ error bound for both the numerator and denominator.

The complexity of computing the numerator in Equation~\ref{eq:sum3} to the required accuracy can be
reduced, for single-precision, by using the fixed-point decomposition presented in
Figure~\ref{fig:decomposition}. This decomposition favors tabulating the tangent computations for
$\tan(a)$ and $\tan(c)$ using embedded memory blocks. In addition, as both $\tan(a)$ and $\tan(b)$
are small, $\tan(a)\tan(b)$ is also very small. Moreover, as $b < 2^{-17}$ it is safe to use
$\tan(b) \approx b$. Therefore, we will use the following approximation for computing the numerator:
\begin{equation}
  n = \tan(c) + \tan(a) + b
  \label{eq:num}
\end{equation}

We need to compute a bound on the error of this approximation. We do this for two cases. First,
$\tan(c) = 0$ and $\tan(a)\tan(b)$ maximal:
\begin{center}
\ttfamily
\begin{tabular}{@{}l@{}}
a = .\phantom{00000000}111111111 \\
b = .\phantom{00000000000000000}111111111111111000
\end{tabular}
\end{center}
In this case the relative error is slightly less than $2^{-25}$, and should be $2^{-26}$. However,
in this case the denominator value is 1 and carries no error, so the accuracy is reached.  Second,
for $\tan(c)$ minimal but greater than zero and $\tan(a)\tan(b)$ maximal, the value for $\tan(a)$
has a lower weight than $\tan(c)$, which pushes the relative error in the summation to $2^{-26}$.
Consequently, computing both $\tan(a)$ and $\tan(b)$ with $1 + \wF + 2$ bits of accuracy suffices. 

\begin{figure}[!t]
  \centering
  \includegraphics[width=0.42\linewidth]{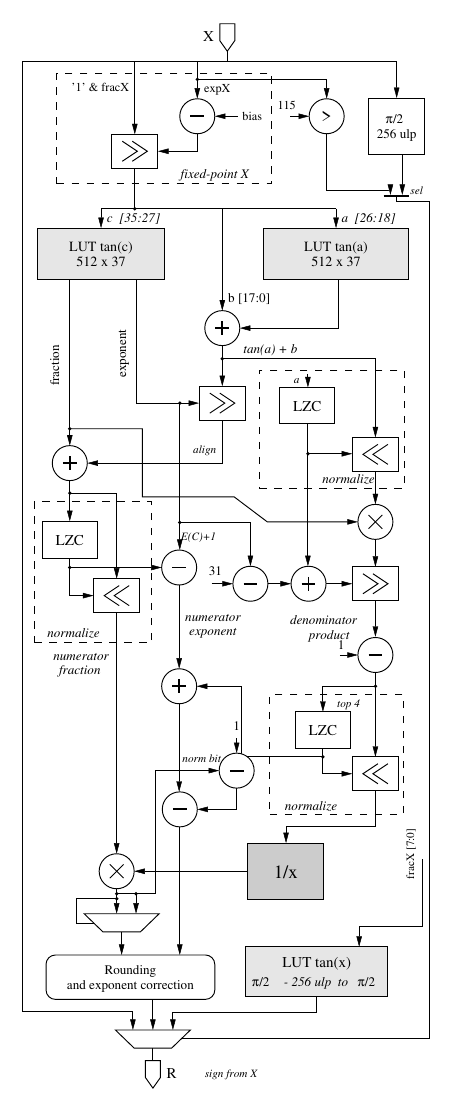}
  \caption{Fixed-point tangent datapath. The circuit computes the magnitude; for in-domain inputs, the output sign bit is copied from $x$ because $\tan(-x)=-\tan(x)$.}
  \label{fig:fixed_architecture}
\end{figure}

The denominator will be computed using a similar approximation as for the numerator.
\begin{equation}
  d = 1 - (\tan(a) + b)\tan(c)
  \label{eq:den}
\end{equation}

This computation involves a possible cancellation which can amplify an existing error by an amount
equal to the cancellation size. This would require computing the subtracted term with additional
accuracy. As the cancellation occurs when the input is close to $\pi/2$ we use an additional table
for the final $256\,\ulp$ before $\pi/2$. Hence, the largest cancellation can now be produced by the
following input:
\begin{center}
\ttfamily
\begin{tabular}{@{}l@{}}
c = 1.10010010; \\
a = .\phantom{00000000}000111001; \\
b = .\phantom{00000000000000000}010000;
\end{tabular}
\end{center}
The cancellation size is 3 bits, and therefore we require 3 additional bits of accuracy in computing
the right term of the subtraction. This requires computing both $\tan(a)$ and $\tan(c)$ with
$1 + \wF + 2 + 3$ bits of precision and $0.5\,\ulp$ of accuracy.

In summary, Equation~\ref{eq:sum3} reduces to:

\begin{equation}
  \tan(a + b+c) = \frac{\tan(a) + \tan(b) + \tan(c)}{1 - (\tan(a) + \tan(b))*\tan(c)}
  \label{eq:sum4}
\end{equation}

\section{Implementation}
The implemented architecture is presented in Figure~\ref{fig:fixed_architecture}. As $a$ and $c$ are
small subsections (9 bits) of the fixed point input, the tangents for all possible bit combinations
can be stored in 36-bit wide data tables:
\begin{itemize}
  \item $\tan(c)$ has a dynamic range between $2^{-8}$ and $2^{11}$. It will be stored in a
        normalized floating-point format with an exponent on 5 bits and a fraction on $\wF + 5$
        bits. The hidden `1' is also stored explicitly in order to save on the decoding logic for 0.
        The total data width in this table is therefore 34 bits (this can easily fit into the M20K embedded memories, which support a precision of up to 40 bits).
  \item $\tan(a)$ has a dynamic range of just 9 positions. We store this value directly in
        fixed-point for a total width of $9 + 23 + 5 = 36 + 1$.
\end{itemize}

The problem has now been reduced to a 36 bit fixed-point multiply and a 36 bit fixed-point divide.
There are also some additions required: although they will be a form of floating point, explained
below. The subtraction will be a simple fixed-point subtraction.

The input number is first converted to a 36 bit fixed-point number by shifting the difference
between the number and the maximum biased input exponent. The fixed point input is then split into
three numbers: $c$ -- bits (35 downto 27), $a$ -- bits (26 downto 18), and $b$, the least
significant 18 bits.

The numerator is calculated largely on the left side of Figure~\ref{fig:fixed_architecture}. The $\tan(a)$
and $b$ numbers are in fixed-point format, and can immediately be added together. The
$\tan(a) + b$ sum may grow by one bit when both $a$ and $b$ approach their maximums. The sum must
then be aligned to the exponent of $c$, which can range from 0 to 19 (127 to 146 in single precision
offset equivalent).

After right shifting the sum $\tan(a) + b$ it can finally be added to the mantissa of $c$. Next,
$\tan(c) + \tan(a) + b$ sum is then normalized. The numerator now exists in a floating point format.

The denominator is calculated largely on the right side of the diagram. The $\tan(a) + b$ sum is
normalized before the multiplication by the mantissa of $\tan(c)$. The local exponent is used to
denormalize the product to a fixed-point number again. The now fixed-point value of
$(\tan(a) + b) \cdot \tan(c)$ is subtracted from 1, and is normalized again before the division. The
maximum cancellation size is 3 positions which simplifies the normalizer implementation.

As presented in the error analysis section, the final division is implemented as an inverse of the
denominator, which is then multiplied by the numerator. The division uses a normalized denominator,
and the multiplier input is a normalized numerator. The product therefore requires only a single bit
normalization, which is implemented as a 2-1 multiplexer. Finally, a rounding stage, along with the
application of special or signaling conditions, is performed.

If the biased input exponent is less than 115, the output and the input are considered the same, as
this is the point where $\tan(x) = x$. This is implemented as an input in the final multiplexer in
Figure~\ref{fig:fixed_architecture}. If the input is within the $256\,\ulp$ prior to $\pi/2$ a tabulated
value is used, which is also an input in the final multiplexer.

\subsection{Fixed and Floating Point Mappings to Agilex~7}

We can also map Equation~\ref{eq:sum4} directly to a floating point datapath. Many modern FPGAs now support hardened floating point operators.

Both datapaths accept an IEEE-754 binary32 argument in radians on each enabled clock edge. For the main computation let $C$ denote the coarse table value for $\tan(c)$ and let $S$ approximate $\tan(a)+b$. The numerator $C+S$ and the denominator $1-CS$ can be formed in parallel. Both circuits normalize the denominator and evaluate its reciprocal using a piecewise quadratic with 512 segments.

They differ in how they form the operands of this reciprocal and the final product.

In the design without hard floating point (Fig.~\ref{fig:fixed_architecture}), the fine table stores a fixed-point value. We add the low-order bits $b$ to this value before aligning the sum with $C$ for the numerator. A second alignment normalizes the same sum for the integer multiplier that forms $CS$. The final multiplier operates on mantissas; a separate exponent path determines the scale of the result.

\begin{figure}[H]
  \centering
  \includegraphics[width=\linewidth,height=0.53\textheight,keepaspectratio]{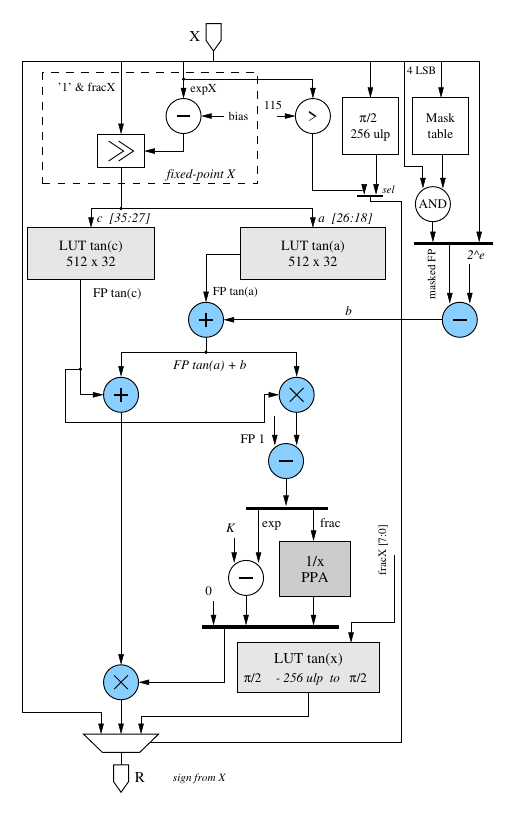}
  \caption{Floating Point Tangent Architecture - Floating Point DSP Block Based Implementation}  
\label{fig:fp_architecture}
\end{figure}

In the hard floating-point design (Fig.~\ref{fig:fp_architecture}), both tables return binary32 values. The figure adapts the hard floating-point architecture of our earlier paper~\cite{arith17} to the present RTL. A floating-point subtraction recovers the residual $b$ after masking the input significand. Six hard floating-point operations implement this extraction, the two sums, the cross product, the subtraction from one, and the final product. The reciprocal polynomial still uses integer multipliers.

Near the pole, rounding $CS$ before subtracting it from one can change the denominator substantially in relative terms. The faithful-rounding bound of the original design therefore does not carry over to this mapping. On roughly 60K test inputs, the largest distances from the nearest binary32 MPFR result were one representable step for the integer design and ten for the hard floating-point design. These are sample maxima, not worst-case bounds. 

\subsection{A Split-range Floating Point Alternative}

The loss of accuracy near the pole comes from forming $1-CS$ after rounding $CS$. We can avoid this subtraction by changing the function that the polynomial approximates. For $r=|x|\leq\pi/4$ we approximate $\tan(r)/r$ and multiply by $r$. For $r>\pi/4$ we set $d=\pi/2-r$, approximate $d\cot(d)$, and multiply by $1/d$. Both ratios approach one as their argument tends to zero. The upper branch still needs a reciprocal, unlike a saturating hyperbolic tangent, but it does not need a table of exceptional values near the pole. Every upper-branch binary32 input is a multiple of $2^{-24}$, so the low 32 bits of the difference from a constant with 56 fractional bits are independent of the input.

The branches share a piecewise quadratic evaluator. Each interval has width $2^{-9}$. We represent the position within the interval by a binary32 number $u\in[1,2)$ whose fraction bits come directly from the reduced argument. Two hard floating-point multipliers and one hard adder evaluate the correction $u(c_1+u c_2)$, not the whole ratio. We add the correction to a fixed-point intercept and retain guard bits through the final scaling product. In the upper branch the reciprocal runs in parallel with the polynomial.

For all 105,451,483 positive binary32 inputs between the small-input bypass and the pole, the arithmetic model returned one of the two binary32 values bracketing the exact tangent, as determined by directed MPFR rounding. Negative inputs use the same magnitude calculation. The RTL matched the model bit for bit on 82,810 vectors, both in portable simulation and with the Agilex~7 DSP simulation models. This distinguishes the exhaustive numerical check of the model from the sampled check of the RTL; neither result asserts correct rounding to nearest.

\section{Results}
\label{sec:results}

\subsection{Routed results on Agilex~7}
We target an AGFB014R24A1E1V (fastest speed grade~1) using Quartus Prime Pro 26.3, build~110, with a single seed compile. Each operator occupies a design partition between preserved launch and capture registers. Table~\ref{tab:agilex_results} gives the routed results. Area is taken from the inclusive operator row of the fitter report and excludes these wrapper registers. We report the multicorner restricted maximum clock frequency, including minimum pulse-width limits, rather than a synthesis estimate.

\begin{table}
  \centering\small
  \caption{{Agilex~7 post-fit results. Frequencies are in MHz. DSP counts are physical blocks placed, not the number of arithmetic operations.}}\label{tab:agilex_results}
  \begin{tabular}{@{}lrrrrrrr@{}}\toprule
  Operator & Target & $F_{\max}$ & Cycles & ALMs & Regs & M20K & DSP \\\midrule
  $\tan(x)$, integer & 800 & 800.64 & 38 & 1314.4 & 3700 & 5 & 9 \\
  $\tan(x)$, hard FP & 770 & 770.42 & 37 & 791.5 & 2990 & 5 & 9 \\
  $\tan(x)$, split range & 800 & 746.83 & 28 & 908.4 & 2925 & 7 & 9 \\
  \midrule
  $\tan(\pi x)$, vendor IP & 800 & 850.34 & 51 & 1403.9 & 4037 & 3 & 10 \\
  $a/b$, faithful IP & 800 & 850.34 & 25 & 232.7 & 636 & 3 & 3 \\
  \bottomrule\end{tabular}
\end{table}

At one input per clock, the hard floating-point mapping saves 523 ALMs and one pipeline stage relative to the integer mapping. 

Despite the more direct mapping to the floating point resources in the FPGA, along with a reduction in logic requirements, the clock frequency is lower, as the DSP Block configured in floating point mode is limited to 770 MHz. The integer mapping meets its 800 MHz target.

Latencies for these two designs count enabled edges including input capture, without the benchmark registers.

The split-range circuit returns a result in 28 cycles rather than 37. At the respective routed maxima this reduces latency from 48.0 to 37.5 ns, but it does not increase throughput: the split-range circuit reaches 746.83 MHz and misses the 800 MHz constraint by 0.089 ns of setup slack. Its limiting setup path runs from the coefficient memory to the first floating-point multiplier. Relative to the hard floating-point mapping of Fig.~\ref{fig:fp_architecture}, it costs another 116.9 ALMs and two M20Ks at the same count of nine placed DSPs. Thus the split trades logic and table storage for lower latency and avoids the loss of accuracy near the pole.

For the Agilex comparison with \cite{dspba}, we generate the single-precision $\tan(\pi x)$ operator from the Altera Floating-Point Functions IP, with range reduction enabled. Its input is in half-turns, not radians. The IP takes 51 cycles, against 38 for the restricted-range integer datapath; the two operators therefore differ in both latency and input contract. We also fit a standalone binary32 divider from the same IP with faithful rounding selected. Its 25 cycles and three DSP blocks are the cost of division alone, not of generating the sine and cosine operands. 

Both IP instances meet the 1.250 ns constraint. The tangent and divider have setup slack of 0.214 ns and 0.295 ns, respectively. Their identical restricted maximum of 850.34 MHz is set by minimum pulse width, not by equal combinational delay. The IP latencies in Table~\ref{tab:agilex_results} are those reported by the generator and exclude the wrapper.

\section{Conclusion}
We have presented the architecture of a faithfully accurate single-precision tangent. Unlike
previous works, the tangent is viewed as a fused operator which, in combination with a careful error
analysis, allows significantly reducing implementation cost. We are able to develop high performance versions of this function using both fixed point and floating point core operators. The floating point implementation is more efficient, but the integer version is actually faster as the DSP Blocks configured in integer modes are faster.

Future work includes generalizing these techniques for larger precision. In such a case $\tan(c)$
and $\tan(a)$ will be too large for direct tabulation. Using the HOTBM approach by Detrey and de
Dinechin \cite{detrey05} would allow computing these to higher precisions with little cost. The
larger multipliers needed in these operators would benefit from the truncated multiplier techniques
presented by Banescu et.\ al.\ \cite{banescu10}.


\end{document}